\documentclass[letter,traditabstract]{aa}
\AtBeginDocument{\nolinenumbers\renewcommand\linenumbers{}}
\usepackage{graphicx}
\usepackage{txfonts}
\usepackage{array}
\usepackage[colorlinks=true,linkcolor=blue,citecolor=blue,urlcolor=blue]{hyperref}
\defcitealias{Hinkle2019}{H19}

\AtBeginDocument{}

\newcommand{\msun}{\mbox{M$_\odot$}}
\newcommand{\rsun}{\mbox{R$_\odot$}}
\newcommand{\lsun}{\mbox{L$_\odot$}}
\newcommand{\kms}{\mbox{km\,s$^{-1}$}}
\newcommand{\masyr}{\mbox{mas\,yr$^{-1}$}}
\newcommand{\teff}{\mbox{$T_{\rm eff}$}}

\begin{document}

\title{The symbiotic X-ray binary V934 Her: A precise orbital characterization with \textit{Gaia}\,DR4 and Doppler data}

\author{
        S.~Y.~Stefanov\inst{1,2}\corrauth{sstefanov@nao-rozhen.org}
        \and A.~K.~Stefanov\inst{3}
        \and K.~A.~Stoyanov\inst{1}
        \and D.~Ruseva\inst{2}
        \and T.~C.~Schiwy\inst{4}
        \and T.~Trifonov\inst{2,4}
        }
\institute{
Institute of Astronomy and National Astronomical Observatory, Bulgarian Academy of Sciences, 72 Tsarigradsko Chaussee Blvd., 1784 Sofia, Bulgaria
\and Department of Astronomy, Sofia University ``St Kliment Ohridski'', 5 James Bourchier Blvd, 1164 Sofia, Bulgaria
\and Observatoire Astronomique de l’Universit\'e de Gen\`eve, Chemin Pegasi 51b, 1290 Versoix, Switzerland
\and Landessternwarte, Zentrum f\"ur Astronomie der Universit\"at Heidelberg, K\"onigstuhl 12, 69117 Heidelberg, Germany
}

\date{Received ...; accepted ...}

\abstract{V934\,Her is one of the few known symbiotic X-ray binaries, in which a neutron star (NS) is paired with an M giant. Its very small spectroscopic mass function implies a nearly pole-on orbit, but neither the binary inclination nor the NS mass has been measured directly. Here we present a complete orbital solution that combines radial velocities (RVs) from five instruments (CfA, NICMASS, the KPNO coud\'e feed, the Fairborn AST and \textit{Gaia}\,DR4 RVS) with \textit{Hipparcos} and \textit{Gaia}\,DR4 epoch astrometry. We fit the giant's spectral energy distribution within a Bayesian framework and use MIST isochrones to estimate its age and mass. The RV variation induced by the long secondary period of the giant is modelled with a suite of Gaussian-process (GP) kernels, of which the best is chosen by Bayesian evidence and performance. A GP correlated-noise component is preferred over one Keplerian signal with $\Delta\ln Z\ge86$. The joint model gives an orbital period of $P=4564\pm15$\,d, an eccentricity of $e=0.279\pm0.004$, an RV semi-amplitude of $K=2.18\pm0.08$\,\kms\ and a direct astrometric inclination of $i=167.5\pm0.5$\,deg, i.e., $12.5^\circ$ from pole-on. The resulting NS mass, $1.36^{+0.15}_{-0.11}$\,\msun, is canonical, and its uncertainty is dominated by that of the giant mass.} 


\maketitle

\section{Introduction}\label{sec:intro}

Symbiotic X-ray binaries (SyXBs) are a rare subclass of interacting
binary systems consisting of a neutron star accreting
matter from the stellar wind of an evolved late-type giant companion 
\citep{Masetti2006, Yungelson2019}. These systems are particularly interesting 
because they provide important astrophysical environments for studying wind-fed
accretion onto neutron stars, neutron-star magnetic fields, rotational evolution
and mass-loss processes in evolved stars. Despite their relatively small known 
population \citep{Yungelson2019, DengLi2024}, symbiotic X-ray binaries represent an 
important link between binary interaction and high-energy astrophysics.

V934\,Her is an X-ray source first identified by \citet{Cooke1978}, which \citet{Forman1978} associated with a \mbox{$V=7.6$\,mag} M giant. The X-ray emission arises from an accreting neutron star that is likely seen pole-on, with aligned magnetic and spin axes \citep{Masetti2002, Galloway2002, Nucita2014}. In \textit{NuSTAR} spectra, \citet{Bozzo2022} found a possible cyclotron resonant scattering feature at $\sim$16\,keV and its first harmonic at $\sim$31\,keV, which would indicate a magnetic field of the order of $10^{12}$\,G. A review of earlier work on the system is given in Sect.\,2 of \citet[][]{Hinkle2019}, hereafter \citetalias{Hinkle2019}. The radial velocities (RVs) of V934\,Her vary with a period near 400\,d. \citet{Galloway2002} detected this variation at $P=404\pm3$\,d, found a correlated $400\pm20$\,d modulation in the X-ray light curve from the \textit{RXTE} All-Sky Monitor, and tentatively interpreted both as the orbital motion of the binary. \citetalias{Hinkle2019} combined their own optical and infrared velocities with those of \citet{Galloway2002}, which together span 35\,yr (1982--2017), and found a much longer orbit, with $P=4391\pm33$\,d, $e=0.354\pm0.036$ and $K=1.915\pm0.097$\,\kms. They identified the 400\,d signal as a long secondary period (LSP) of the semiregular giant, which also pulsates with periods of 28--44\,d \citep{Goranskij2012,Gromadzki2013}. The orbit has a very small mass function, \citetalias{Hinkle2019} estimates it at \mbox{$f(m)=0.00217\pm0.00047$\,\msun}; by assuming \mbox{$M_{\rm NS}=1.35$\,\msun\ } and a giant mass of \mbox{1.4--1.7\,\msun,} they derive an inclination of $11.3\pm0.4$\,deg, i.e., a nearly pole-on orbit. Their abundance analysis showed a slightly metal-poor giant, with \mbox{$[{\rm Fe/H}]=-0.60\pm0.10$} and \mbox{$[\alpha/{\rm Fe}]=+0.27\pm0.16$,} whose carbon and nitrogen abundances \mbox{($[{\rm C/H}]=-0.59\pm0.06$,} \mbox{$[{\rm N/H}]=-0.20\pm0.08$)} and low carbon isotope ratio \mbox{($^{12}$C/$^{13}$C\,$=10\pm4$)} show evidence of mixing during the first dredge-up.

\section{Observations}\label{sec:data}

\subsection{Radial-velocity measurements}\label{sec:rv}

We used 245 RV measurements from five instruments that span over 35\,yr: four from the compilation of \citetalias{Hinkle2019} and one from \textit{Gaia}\,DR4 \citep{GaiaDR4}. They are: CfA, 83 velocities from high-resolution spectra around 5200\,\AA\ (1982--1984 and 1991--1996; \citealt{Galloway2002}); NICMASS, 6 $H$-band velocities from the Mount Stromlo 1.88\,m coud\'e spectrograph ($R\approx24\,000$; 2001--2002); KPNO coud\'e, 32 velocities near 1.005\,$\mu$m from the KPNO 0.9\,m coud\'e feed ($R\approx21\,500$; 2004--2014); AST Fairborn, 44 velocities from the Tennessee State University 2\,m Automatic Spectroscopic Telescope (3800--8260\,\AA, $R\approx25\,000$; 2015--2017; \citealt{Eaton2007}). We also use 80 \textit{Gaia}\,DR4 RVS epoch velocities taken in the period of 2014.81--2020.01 \citep{Blomme2026,Sartoretti2026}, simultaneous with the epoch astrometry (\autoref{sec:gaia}). The NICMASS and KPNO velocities were measured by cross-correlation against the IAU standard $\delta$\,Oph at $-19.1$\,\kms. \citetalias{Hinkle2019} give no individual uncertainties, so we assign half the last tabulated digit: 0.005\,\kms\ for CfA (tabulated to 0.01\,\kms) and 0.05\,\kms\ for the other three sets (0.1\,\kms); for \textit{Gaia}~RVS we keep the published uncertainties. Of the 172 velocities in Table~1 of \citetalias{Hinkle2019}, we chose not to use the five Phoenix velocities, the FTS velocity (1988), and the NICMASS velocity from KPNO (2000), because each of these sets would need its own offset and jitter, i.e. six additional free parameters for only seven additional velocities.

\subsection{Astrometry}\label{sec:gaia}
We use the \textit{Gaia} Data Release 4 epoch astrometry measurements \citep{GaiaDR4,Hernandez2026}. \textit{Gaia} presents a single-star solution with RUWE\,=\,6.38, and the DR4 spurious-signal table flags a long-period ($P\approx3800$\,d) circular astrometric signal. We use the 1219 along-scan CCD measurements from 138 field-of-view transits between 2014.81 and 2020.05, each with its scan angle, parallax factor and uncertainty. We combine \textit{Gaia} with the \textit{Hipparcos} intermediate astrometric data (IAD) of the new reduction \citep{vanLeeuwen2007}, recalibrated with \texttt{htof} \citep{Brandt2021,Brandt2023}: 211 one-dimensional along-scan measurements from 53 orbits between 1990.03 and 1993.11. 
Both astrometric data sets are fitted with the same orbit; the 3.1-yr \textit{Hipparcos} mission adds an arc of the orbit 26\,yr (about two orbital periods) before \textit{Gaia}.

\section{Joint radial-velocity and astrometric model}\label{sec:model}

We modelled the data described in \autoref{sec:data} using \texttt{Exo-Striker} \citep{Trifonov2019}. \texttt{Exo-Striker} is an open-source Python toolbox with a graphical interface and a Fortran backend used for the analysis of exoplanet orbits. It models RVs, transit photometry, transit-timing variations and astrometry. \texttt{Exo-Striker} can fit both Keplerian and self-consistent N-body orbits to all data sets jointly with a separate offset and jitter term for each instrument. The LSP manifestation in the RVs can be treated with Gaussian processes (GPs) through \texttt{celerite} \citep{ForemanMackey2017}. For parameter estimation, \texttt{Exo-Striker} provides maximum-likelihood optimisation, Monte Carlo Markov chain sampling \citep{emcee} and nested sampling with \texttt{dynesty} \citep{Skilling2004, Speagle2020}.

Using \texttt{Exo-Striker}, we jointly model the available RVs and epoch astrometry of V934\,Her. The orbit of the giant around the centre of mass is Keplerian with period $P$, semi-amplitude $K$, eccentricity $e$, argument of periastron $\omega$, mean anomaly $M_0$ at the reference epoch (BJD\,2445072.3976, the first spectral measurement), inclination $i$, and longitude of the ascending node $\Omega$. All these elements describe the velocities as well as the astrometric data. Each of the five velocity data sets $k$ has its own offset $\gamma_k$ and jitter $s_k$, added in quadrature to the measurement uncertainties $\sigma_n$. The NS light contribution in the \textit{Hipparcos} and \textit{Gaia} bands is negligible, so the binary photocentre practically coincides with that of the M giant. The angular semi-major axis of the astrometric orbit is therefore not a free parameter but follows from the velocity orbit and the parallax, $\alpha=a_1\varpi$ with $a_1=KP\sqrt{1-e^2}/(2\pi\sin i)$. Thus, the astrometry constrains the orbital orientation through $i$ and $\Omega$, while the orbital size is linked to the RV solution and parallax. We fitted the \textit{Hipparcos} intermediate data and \textit{Gaia} along-scan epoch astrometry jointly with the RVs using ExTRA\footnote{\url{github.com/TSchiwy/ExTRA} -- developed by T.~C.~Schiwy.}, integrated into \texttt{Exo-Striker}. Each measurement is modelled as a five-parameter single-star astrometric solution, expressed as offsets from the catalogue values of \textit{Gaia} DR4, plus the Keplerian reflex motion of the star projected onto the scan direction. 

All priors are listed in \autoref{tab:fit}. The velocity offsets share a prior $\mathcal{N}(-47.36, 0.30)$\,\kms, centred on the systemic velocity of \citetalias{Hinkle2019} but $5\sigma$ wide to allow for zero-point differences between instruments with different spectral regions, templates, and wavelength calibrations. The jitters have uniform priors between 0.1 (0.05 for \textit{Gaia} RVS) and 1\,\kms; for the four sets of \citetalias{Hinkle2019}, which lack published uncertainties, they represent the full measurement noise. $P$, $K$ and $e$ have wide uniform priors, $\omega$, $\Omega$ and $M_0$ uniform priors over 360-deg windows that do not split the posterior, and $i$ a uniform prior between 0 and 180\,deg.
For sampling, we used the Python package \texttt{dynesty} implemented in \texttt{Exo-Striker} with the random-slice sampler, multi-ellipsoidal bounds, and 50 live points per free parameter.

Since the dynamical model can only estimate the mass function of the binary
\begin{equation}
    f(m)=\frac{M_{\rm NS}^3\sin^3 i}{(M_{\rm giant}+M_{\rm NS})^2}=\frac{P K^3 (1-e^2)^{3/2}}{2\pi G},
\end{equation}
the neutron star mass $M_{\rm NS}$ can be calculated by adopting a value for $M_{\rm giant}$. Instead of adopting $1.6\,\msun$ from \citetalias{Hinkle2019}, we estimate the mass of the giant star by fitting its spectral energy distribution (SED) and then fitting isochrones to the calculated luminosity and temperature. For this, we employed the Python package \texttt{ARIADNE} \citep{Vines2022}. This tool uses model-averaging Bayesian methods to fit stellar SEDs and to constrain ages and masses using MIST isochrones \citep{Dotter2016,Choi2016}. This analysis is explained in detail in \autoref{sec:giant}. The best-fit age and mass of the giant star are $5.6^{+4.4}_{-2.8}$ Gyr and $1.08^{+0.26}_{-0.17}$\,\msun. Using this, we adopt a prior on $M_{\rm giant}$ of $\mathcal{N}(1.08, 0.22)$\,\msun, truncated to 0.5--2.5\,\msun, which covers the MIST posterior beyond its 3$\sigma$ points (0.65 and 1.99\,\msun). Our mass measurement, $1.08^{+0.26}_{-0.17}$\,\msun, is lower than the 1.6\,\msun\ of \citetalias{Hinkle2019} (see \autoref{sec:giant}).

To account for the LSP, we compare four models: a single Keplerian orbit (M1); a Keplerian orbit plus a GP on the velocities with the SHO (M2), quasi-periodic (QP; M3) or double SHO (dSHO; M4) kernel. The kernels and their hyperparameters are defined in \autoref{app:gp}. All three kernels have common hyperparameters: amplitude $\sigma$, with $\sigma^2$ the variance of the GP, and the LSP period $P_{\rm GP}$, for which we adopt priors between 300 and 600\,d around the $\approx$400-d signal (\citealp{Galloway2002}; \citetalias{Hinkle2019}); most other hyperparameters have log-uniform priors (\autoref{tab:fit}). We compare the models through their Bayesian evidences $\ln Z$ from \texttt{dynesty} (\autoref{tab:logz}).

\section{Results}\label{sec:results}

\begin{figure*}[p]
\centering
\includegraphics[width=\textwidth]{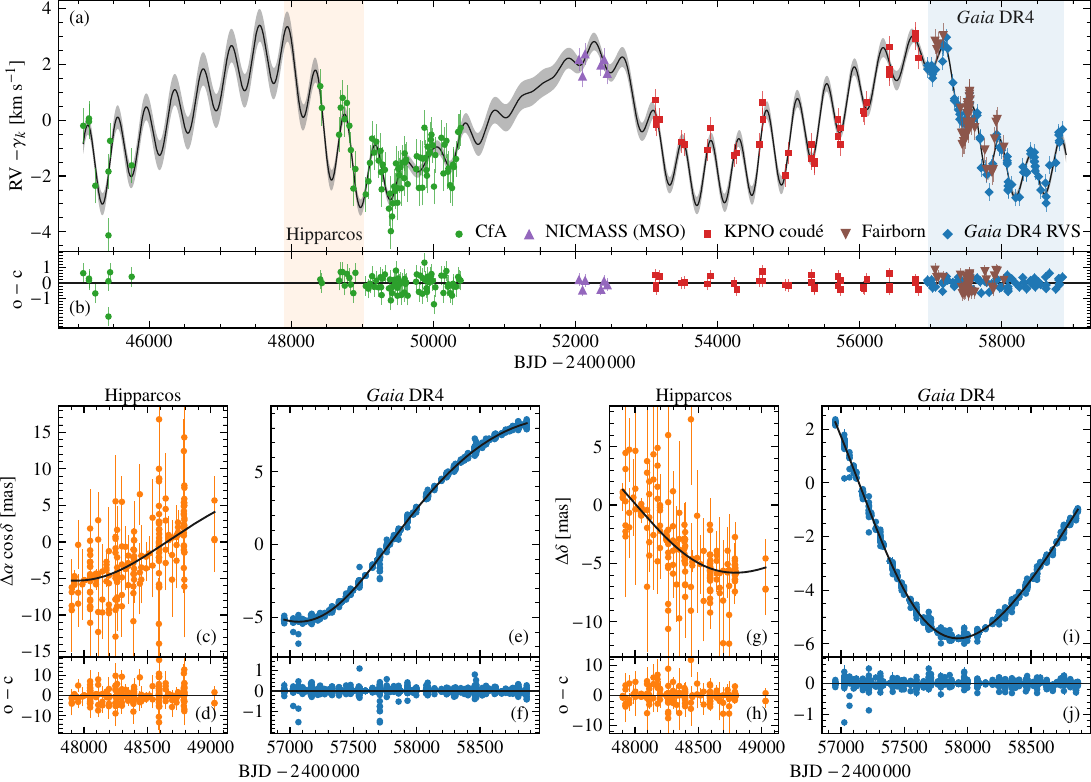}
\caption{Joint fit of the radial velocities and the \textit{Hipparcos} and \textit{Gaia} DR4 absolute astrometry with the Keplerian + SHO GP model. (a) Radial velocities after subtracting the fitted offset $\gamma_k$ of each data set. The black line is the model and the grey band its $\pm1\sigma$ GP uncertainty. Residuals of the model are shown in (b). (c)--(j) Orbital motion of the photocentre in $\Delta\alpha\cos\delta$ (c--f) and $\Delta\delta$ (g--j) after subtracting the fitted position, parallax and proper motion, from the \textit{Hipparcos} intermediate astrometric data (211 along-scan measurements; c, d, g, h) and the \textit{Gaia} DR4 epoch astrometry (1219 along-scan measurements; e, f, i, j), each with its residuals below.}\label{fig:rvast}
\end{figure*}

\begin{figure*}[p]
\begin{minipage}[t]{\columnwidth}
\centering
\includegraphics[width=\columnwidth]{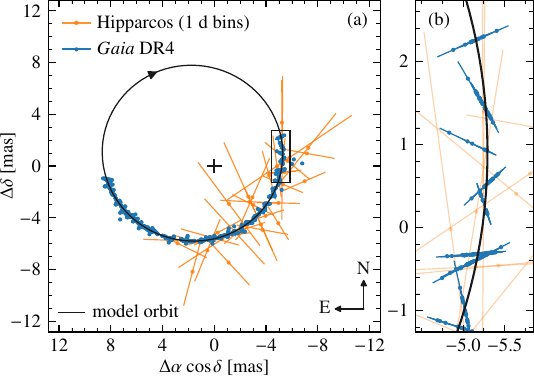}
\caption{Sky-projected photocentre orbit of the giant from the maximum-likelihood Keplerian + SHO GP model (black; the arrow shows the direction of motion). (a) \textit{Gaia} DR4 along-scan measurements (blue) and \textit{Hipparcos} data in 1\,d bins (orange), with $\pm1\sigma$ along-scan errors; the cross marks the centre of mass. (b) Boxed region of (a), enlarged. With $P \approx 4564$\,d, the \textit{Hipparcos} epochs cover the same orbital arc as \textit{Gaia}, two periods earlier.
}\label{fig:skyorbit}
\end{minipage}\hfill
\begin{minipage}[t]{\columnwidth}
\centering
\includegraphics[width=\columnwidth]{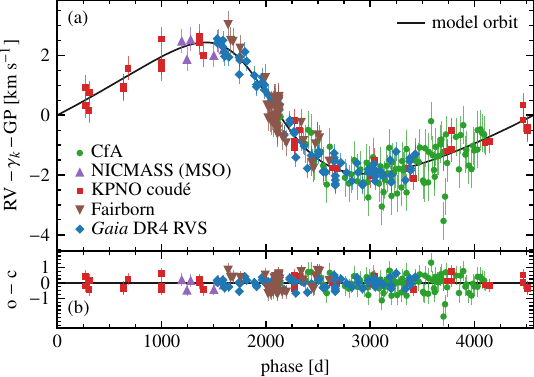}
\caption{Radial velocities folded on the orbital period of the maximum-likelihood M2 model ($P=4565.9$\,d; phase zero where the Keplerian velocity crosses zero while increasing, BJD\,2446290.1), after subtracting the fitted offset $\gamma_k$ of each data set and the GP mean. The black line in (a) is the Keplerian orbit, and (b) shows the residuals; the error bars include the fitted jitters.}\label{fig:rvphase}
\end{minipage}
\end{figure*}

The Bayesian evidences $(\ln Z)$ of the four models are presented in \autoref{tab:logz}, and their priors and posteriors are in \autoref{tab:fit}. A comparison of the resulting binary orbital parameters from the models is shown in \autoref{fig:nsmodels}. All three GP models are preferred over the single Keplerian orbit (M1) by $\Delta\ln Z\ge86.5$. Following \citetalias{Hinkle2019}, we also modelled the LSP as a second Keplerian orbit, but this model is strongly disfavoured, with $\Delta\ln Z=-38.3$ relative to M2, and we do not consider it further.

Among the GP models, the QP kernel (M3) formally has the strongest evidence, $\Delta\ln Z=5.8\pm0.4$ above the SHO kernel (M2), and the dSHO kernel (M4) has the same evidence as M2 ($\Delta\ln Z=-0.1\pm0.4$). In M3, however, the decay timescale converges to the lower end of its prior, $\ell=478^{+405}_{-152}$\,d, close to the period of coherence that we associate with the LSP ($427^{+34}_{-22}$\,d; \autoref{tab:fit}); and the hyperparameter $b$ is unconstrained ($0.0015^{+0.2174}_{-0.0015}$; \autoref{tab:fit}). In M4, the additional parameters of the second SHO are unconstrained ($f=4^{+223}_{-4}\times10^{-4}$, $\delta Q=2.5^{+19.6}_{-2.4}$), and its orbit matches that of M2. We therefore adopt M2, the simplest GP model of all, whose hyperparameters are nevertheless well constrained by the data.

With M2, we measure an orbit with a period of $P=4564\pm15$\,d, an eccentricity of $e=0.279\pm0.004$, and an RV semi-amplitude of $K=2.18\pm0.08$\,\kms -- longer and less eccentric than the orbit that \citetalias{Hinkle2019} found from the velocities alone ($P=4391\pm33$\,d, $e=0.354\pm0.036$ and $K=1.915\pm0.097$\,\kms). The velocities and the astrometry against time are shown in \autoref{fig:rvast}, the astrometric orbit on the sky in \autoref{fig:skyorbit}, the phase-folded velocities in \autoref{fig:rvphase}, and the posteriors of the orbital elements, GP hyperparameters, and astrometric parameters in \autoref{fig:corner}. The astrometry measures the inclination directly, $i=167.5\pm0.5$\,deg, i.e. $12.5^\circ$ from pole-on, confirming the nearly face-on geometry inferred by \citetalias{Hinkle2019} and supporting a pole-on view of the neutron star if its spin is aligned with the orbit. It also gives an orbit-corrected parallax of $1.749\pm0.007$\,mas ($d=571.8^{+2.5}_{-2.4}$\,pc), 0.36\,mas larger than that of the DR4 single-star solution, and the proper motion of the barycentre (\autoref{tab:fit}), which differs by 3.2\,\masyr\ from the DR4 single-star value.

\section{Conclusions}\label{sec:conclusions}

We present the first joint fit of the RVs of V934\,Her with the \textit{Hipparcos} and \textit{Gaia}\,DR4 epoch astrometry. A Keplerian orbit plus a GP describes the data decisively better than one Keplerian orbit. With the adopted SHO kernel, the orbit has $P=4564\pm15$\,d, $e=0.279\pm0.004$ and $K=2.18\pm0.08$\,\kms. The astrometry measures the inclination directly, $i=167.5\pm0.5$\,deg, and confirms that we see the system nearly pole-on; it also gives an orbit-corrected distance of $571.8^{+2.5}_{-2.4}$\,pc, with a parallax 0.36\,mas larger than that of the DR4 single-star solution. With a giant mass of $1.08^{+0.26}_{-0.17}$\,\msun\ from the SED and MIST isochrones, the neutron star has $M_{\rm NS}=1.36^{+0.15}_{-0.11}$\,\msun, independent of how the LSP is modelled. Its uncertainty is dominated by that of the giant mass, so a better giant mass, together with \textit{Gaia}\,DR5 epoch astrometry covering most of an orbit, will constrain it further.

\begin{acknowledgements}
This work has made use of data from the European Space Agency (ESA) mission \textit{Gaia} (\url{https://www.cosmos.esa.int/gaia}), processed by the \textit{Gaia} Data Processing and Analysis Consortium (DPAC). Funding for the DPAC has been provided by national institutions, in particular the institutions participating in the \textit{Gaia} Multilateral Agreement. This research has made use of the SIMBAD database and the VizieR catalogue access tool, operated at CDS, Strasbourg, France. 
S.S., T.T., D.R. acknowledge support by the Bulgarian National Science Fund (BNSF) program “VIHREN–2021” project No. KP–06–DV/5/15.12.2021. 
A.S. acknowledges support of the Swiss National Science Foundation under grant number TMSGI2\_211697. 
K.S. acknowledges support from the project KP-06-H98/8 ``Accretion flows in binary stars'' funded by the Bulgarian National Science Fund.
\end{acknowledgements}

\section*{Data availability}
The CfA, NICMASS, KPNO coud\'e and Fairborn velocities are available from \citetalias{Hinkle2019} (Table~1; VizieR~J/ApJ/872/43), the \textit{Hipparcos} intermediate astrometric data from the \textit{Hipparcos}-2 Interactive Data Access Tool \citep{vanLeeuwen2007}, recalibrated with \texttt{htof} \citep{Brandt2021,Brandt2023}, and the \textit{Gaia}\,DR4 data from the ESA \textit{Gaia} Archive.

\bibliographystyle{aa}
\bibliography{v934her_v2}

\clearpage
\begin{appendix}

\section{Luminosity and mass of the M giant}\label{sec:giant}

We fitted the giant star's SED with \texttt{ARIADNE} \citep{Vines2022}, which compares observed photometry with synthetic photometry from model-atmosphere grids and combines fits from several grids via Bayesian model averaging, weighting each grid by its evidence. We used the BT-Settl, BT-NextGen and BT-COND model grids \citep{Allard2012}, fitted to photometric measurements of V934\,Her in different bands. \autoref{tab:sed} contains the full set of photometric points, which consists of Tycho $B_T$, $V_T$ \citep{Hog2000}, \textit{Gaia}\,DR3 $G$, $G_{\rm BP}$, $G_{\rm RP}$ \citep{GaiaDR3}, TESS \citep{Ricker2015}, 2MASS $J$, $H$, $K_s$ \citep{Skrutskie2006}, WISE $W1$, $W3$, $W4$ \citep{Wright2010} and SDSS $g$, $r$, $i$, $z$ magnitudes synthesised from the \textit{Gaia}\,DR3 XP spectra \citep{GaiaXPsynth2023}, for which we adopted an uncertainty floor of 0.02\,mag. We excluded the $W2$ measurement because of detector saturation, and GALEX because the ultraviolet flux is not entirely photospheric. For each band, \texttt{ARIADNE} fits an additional noise term added in quadrature to the photometric uncertainty. The free parameters are \teff, $\log g$, [Fe/H], distance, radius and $A_V$ (\citealt{Fitzpatrick1999} extinction law with $R_V=3.1$). For the effective temperature and metallicity, we adopt the values from \citetalias{Hinkle2019}. They agree with the spectroscopic APOGEE DR17 values \citep{Abdurrouf2022} and Gaia DR3 GSP Phot \citep{GaiaDR3}: $\teff\sim\mathcal{N}(3650,100)$\,K and $[{\rm Fe/H}]\sim\mathcal{N}(-0.64,0.10)$. For surface gravity, stellar radius and line-of-sight extinction we adopt $\log g\sim\mathcal{U}(0,2)$, $R\sim\mathcal{U}(20,300)$\,\rsun, and $A_V\sim\mathcal{U}(0,0.3)$\,mag, respectively. The distance prior matches a parallax of $1.749 \pm 0.008$\,mas, which we obtain from a preliminary fit of the Gaia astrometric data. \texttt{ARIADNE} uses the nested-sampling algorithm implementation \texttt{dynesty} \citep{Speagle2020} realised with 500 live points to build the posterior parameter distributions.

\begin{figure}[!t]
\centering
\includegraphics[width=\columnwidth]{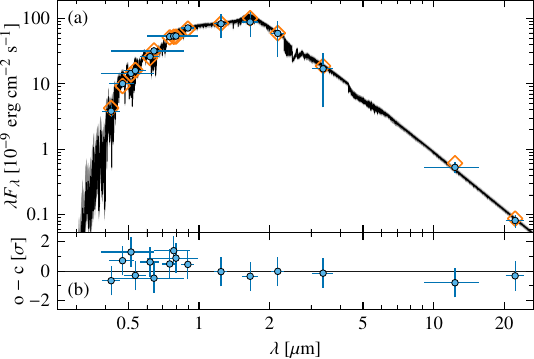}
\caption{SED of V934\,Her (a) and residuals in units of $\sigma$ (b): fitted photometry in light-blue circles; error bars include the fitted noise terms; horizontal bars show the filter widths. The best model is in black and its synthetic photometry in the used bands in orange diamonds.}\label{fig:sed}
\end{figure}

The best fit (\autoref{fig:sed}) gives  $\teff = 3633^{+94}_{-98}$\,K, $R=96.6^{+5.4}_{-3.7}$\,\rsun, $L=1465^{+172}_{-117}$\,\lsun, $A_V=0.14^{+0.11}_{-0.08}$\,mag, and $d=570\pm7$\,pc. Our luminosity is 22\,per\,cent higher than the $1200\pm200$\,\lsun\ of \citetalias{Hinkle2019}: 10\,per\,cent come from the larger distance (570 instead of 544\,pc), and the rest from their averaging of a blackbody estimate, with a lower value from the $K$-band bolometric correction. To estimate the mass and age of the giant star in V934\,Her we used \texttt{ARIADNE}'s isochrone fitting routine, which employs the MESA Isochrones and Stellar Tracks \citep[MIST v1.2;][]{Dotter2016,Choi2016}. MIST is available only for $[\alpha/{\rm Fe}]=0$, whereas the giant is $\alpha$-enhanced ($[\alpha/{\rm M}]=+0.30\pm0.01$ from APOGEE~DR17 and $[\alpha/{\rm Fe}]=+0.27\pm0.16$ from \citetalias{Hinkle2019}); we therefore matched the isochrones on the total metallicity. Following \citet{Salaris1993}, an $\alpha$-enhanced mixture is equivalent to a scaled-solar one with the metallicity increased by the factor $f = 0.638\,f_\alpha + 0.362$, where $f_\alpha = 10^{[\alpha/{\rm Fe}]}$, thus $[{\rm M/H}] = [{\rm Fe/H}] + \log_{10} f$. With $[{\rm Fe/H}]=-0.60\pm0.10$ from \citetalias{Hinkle2019} and $[\alpha/{\rm M}]=+0.30\pm0.01$ from APOGEE~DR17, the total metallic content is $[{\rm M/H}]=-0.43\pm0.08$, and we adopt $[{\rm M/H}]\sim\mathcal{N}(-0.43,0.10)$.

\begin{figure}[!t]
\centering
\includegraphics[width=\columnwidth]{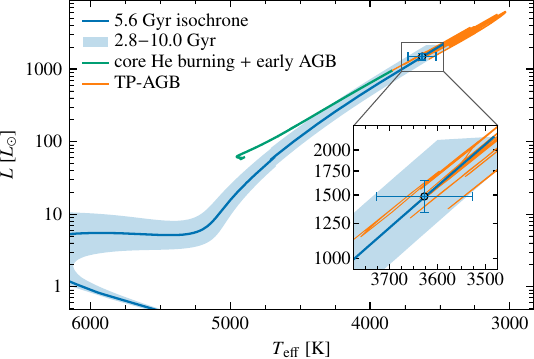}
\caption{HR diagram with the MIST isochrone at the posterior-median age of 5.6 Gyr and $[{\rm Fe/H}]=-0.50$, the grid point nearest to $[{\rm M/H}]=-0.43$; its core He-burning and early-AGB phases are in green, the TP-AGB in orange. The band spans the isochrones of the 68 per cent age interval (2.8--10.0 Gyr) up to the RGB tip. The point marks the SED effective temperature and luminosity, and the inset enlarges the region around it.}\label{fig:hrd}
\end{figure}

\begin{table}[!ht]
\caption{Photometry used in the SED fit. SDSS magnitudes are synthesised from the \textit{Gaia}\,DR3 XP spectra.}
\label{tab:sed}
\centering
\renewcommand{\arraystretch}{1.1}
\setlength{\tabcolsep}{4.5pt}
\begin{tabular*}{\columnwidth}{@{\extracolsep{\fill}}lrlr}
\hline\hline
\multicolumn{1}{c}{Band} & \multicolumn{1}{c}{mag} & \multicolumn{1}{c}{Band} & \multicolumn{1}{c}{mag} \\
\hline
Tycho $B_T$ & $9.656\pm 0.020$ & TESS & $5.745\pm 0.006$ \\
Tycho $V_T$ & $7.804\pm 0.011$ & SDSS $z$ (XP) & $5.573\pm 0.020$ \\
SDSS $g$ (XP) & $8.402\pm 0.020$ & 2MASS $J$ & $4.169\pm 0.202$ \\
\textit{Gaia} $G_{\rm BP}$ & $7.889\pm 0.006$ & 2MASS $H$ & $3.318\pm 0.188$ \\
SDSS $r$ (XP) & $7.076\pm 0.020$ & 2MASS $K_s$ & $2.988\pm 0.230$ \\
\textit{Gaia} $G$ & $6.752\pm 0.003$ & WISE $W1$ & $3.036\pm 0.221$ \\
SDSS $i$ (XP) & $6.100\pm 0.020$ & WISE $W3$ & $2.963\pm 0.030$ \\
\textit{Gaia} $G_{\rm RP}$ & $5.685\pm 0.005$ & WISE $W4$ & $2.841\pm 0.050$ \\
\hline
\end{tabular*}
\end{table}

\autoref{fig:hrd} shows the giant star's position on the best-fitting isochrones. It sits near the tip of the red giant branch (RGB) with a best-fit age of $5.6^{+4.4}_{-2.8}$ Gyr and $1.08^{+0.26}_{-0.17}$\,\msun. The early asymptotic giant branch (AGB, green line on \autoref{fig:hrd}) ends with luminosities lower than what we measure, and the only AGB solutions are the thermally pulsating AGB (TP-AGB, orange line on \autoref{fig:hrd}). They lie on top of the RGB in the HR diagram and also match the star's luminosity and effective temperature (\autoref{fig:hrd}, inset). The TP-AGB phase of the MIST models at $\approx$\,1\,\msun\ lasts 1.3--1.4\,Myr in total, of which only 0.26--0.37\,Myr is spent within $\pm1\sigma$ of the measured luminosity, compared to 0.78--0.80\,Myr on the RGB. The TP-AGB phase corresponds to a star with a mass of $1.02^{+0.26}_{-0.15}$\,\msun, marginally lower than the RGB solutions. Due to the small difference, we adopt the RGB mass of $1.08^{+0.26}_{-0.17}$\,\msun.

\begin{table}[!htb]
\caption{Parameters of the M giant from the \texttt{ARIADNE} SED fit and MIST isochrones.}
\label{tab:giant}
\centering
\renewcommand{\arraystretch}{1.25}
\begin{tabular*}{\columnwidth}{@{\extracolsep{\fill}}lr}
\hline\hline
Parameter & Value \\
\hline
$\teff$ [K] & $3633^{+94}_{-98}$ \\
Radius [\rsun] & $96.6^{+5.4}_{-3.7}$ \\
Luminosity [\lsun] & $1465^{+172}_{-117}$ \\
Metallicity $[{\rm Fe/H}]$ & $-0.65^{+0.09}_{-0.09}$ \\
Total metallicity $[{\rm M/H}]$ & $-0.43^{+0.10}_{-0.10}$ \\
$A_V$ [mag] & $0.14^{+0.11}_{-0.08}$ \\
Mass [\msun] & $1.08^{+0.26}_{-0.17}$ \\
Age [Gyr] & $5.6^{+4.4}_{-2.8}$ \\
\hline
\end{tabular*}
\end{table}

\section{Gaussian-process modelling of the long secondary period}\label{app:gp}
A Gaussian process (GP) is formally defined as `collection of random variables, any finite number of which have a joint Gaussian distribution’ \citep{Rasmussen2006}. GPs are commonly used in the community choice to model and interpret stellar activity. The first works that utilised them for modelling temporally correlated stellar-nuisance signals were in the 2010s, when GPs frameworks were primarily used to model stellar oscillation and granulation (e.g. \citealp{Hou2014,Barclay2015}; see \citealp{ForemanMackey2017} and references therein for a review). The main advantage of GPs is their ability fit time-series data, given a specific closed-form expression that describes the covariance between observations as a function of their temporal difference $\Delta t$.

In the context of cool (GKM) dwarfs, the covariance between observations is often assumed to depend on a certain period (associated with the stellar-rotation period) and to weaken exponentially over time (see \citealp{Haywood2016,Stefanov_thesis} and references therein). These two assumptions motivate the quasi-periodic (QP) kernel
\begin{equation}
    k(\Delta t) = k^2\exp\left[
    -\frac{\Delta t^2}{2\tau^2}
    -\frac{\sin^2\left(\pi\Delta t/P\right)}{2\eta^2}
    \right],
    \label{eq:qp_kernel}
\end{equation}
where $k^2$ is the maximum amplitude of the kernel, $\tau$ is the timescale of coherence, $P$ relates to the stellar-rotation period $P_\text{rot}$, and $\eta$ quantifies the feature complexity of the kernel (hereafter the `sinescale'). The QP kernel is a product of the two aforementioned assumptions, each with its own individual representation. In particular, the first assumption of a periodicity in covariance motivates a simple-harmonic-oscillator (SHO) kernel of the form
\begin{equation}
    k(\Delta t) = k^2\exp\left[
    -\frac{\sin^2\left(\pi\Delta t/P\right)}{2\eta^2}
    \right].
    \label{eq:sho_kernel}
\end{equation}

We work with three \texttt{celerite} implementations of similar covariance assumptions; specifically, their SHO kernel
\begin{align}
    &k_\text{SHO}(\Delta t; S_0, \omega_0,Q) =
    S_0\omega_0Q \exp\left[-\frac{\omega_0\Delta t}{2Q}\right]\times\\
    &\begin{cases}
        \cosh{(\eta\omega_0\Delta t)} +
            \dfrac{1}{2\eta Q}\sinh{(\eta\omega_0\Delta t)}, & 0 < Q < 1/2\\
        2(1+\omega_0\Delta t), & Q = 1/2\\
        \cos{(\eta\omega_0\Delta t)} +
            \dfrac{1}{2\eta Q} \sin{(\eta\omega_0\Delta t)},& 1/2 < Q,
    \end{cases} \nonumber
\end{align}
their double SHO (dSHO) kernel
\begin{align}
    k_\text{dSHO}(\Delta t; \sigma, P, Q_0,\delta Q_0, f)=\,&k_\text{SHO}(\Delta t; S_1,\omega_1,Q_1)\,+\\
    &k_\text{SHO}(\Delta t; S_2,\omega_2,Q_2),\nonumber
\end{align}
where
\begin{align}
    Q_1 &= \frac{1}{2}+Q_0+\delta Q, & Q_2 &= \frac{1}{2}+Q_0,\\
    \omega_1 &= \frac{4\pi Q_1}{P\sqrt{4Q_1^2-1}}, & \omega_2 &= \frac{8\pi Q_2}{P\sqrt{4Q_2^2-1}},\\
    S_1 &= \frac{\sigma^2}{(1+f)\,\omega_1 Q_1}, & S_2 &= \frac{f\sigma^2}{(1+f)\,\omega_2 Q_2},
\end{align}
and the QP-kernel variant
\begin{equation}
    k_\text{QP}(\Delta t) = \frac{\sigma^2}{2+b}
    \exp\left[-\frac{\Delta t}{\ell}\right] \left[
    \cos\left(\frac{2\pi\Delta t}{P}\right)+1+b
    \right].
\end{equation}
In all three kernels $\sigma^2=k(0)$; for the SHO, $\sigma^2=S_0\omega_0Q$ and $P=2\pi/\omega_0$.

We must be particularly careful in interpreting these hyperparameters, regardless of the chosen GP kernel. For GKM dwarfs, for example, the characteristic period of the QP kernel $P$ is associated with the stellar-rotation period, and the timescale can be somewhat associated with the evolution of activity regions on their stellar surfaces. In giants, however, the stellar-rotation period can fall within the LSP range, which may confound the measurement of $P$. The nature of LSPs in giant stars is not fully understood; they may arise from activity regions, radial or non-radial pulsations, additional low-mass companions, an ellipsoidal shape of the stellar surface, episodic dust formation, or other mechanisms \citep{Wood2004,Percy2023,Skowron2026}. A GP kernel cannot distinguish between these mechanisms, especially if none dominate. Finally, the GP kernel is fitted simultaneously with the high-amplitude long-period Keplerian signal caused by the presence of the NS. It is therefore possible that a portion of this long-term signal is erroneously recognised by the GP as a covariance structure, which could bias the parameters of the long-term signal (e.g. \citealp{Stefanov2025_gj3998}), the GP hyperparameters (e.g. \citealp{Bortle2021}), or completely fail the GP fit in RV (e.g. \citealp{Artigau2026}). All of this impedes the interpretation of GP hyperparameters; as such, we refrain from making strong claims and shall simply comment on the correlation structure of the LSP.

\section{Supplementary figures and tables}\label{app:extra}

\begin{figure*}[p]
\centering
\includegraphics[width=\textwidth]{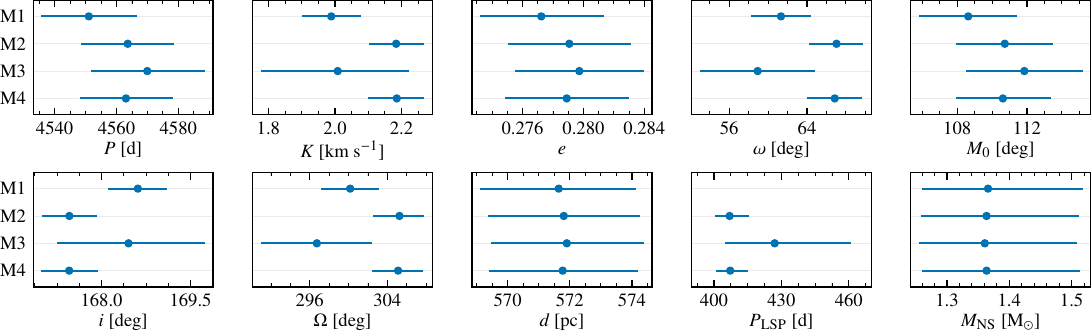}
\caption{Comparison of the four models: medians and 68.3\,per\,cent intervals of the fitted orbital elements, the distance, the coherence period of the LSP ($P_{\rm GP}$ in M2--M4; M1 has no LSP term) and $M_{\rm NS}$ (with the MIST giant mass).}\label{fig:nsmodels}

\vspace{3mm}
\includegraphics[width=448pt]{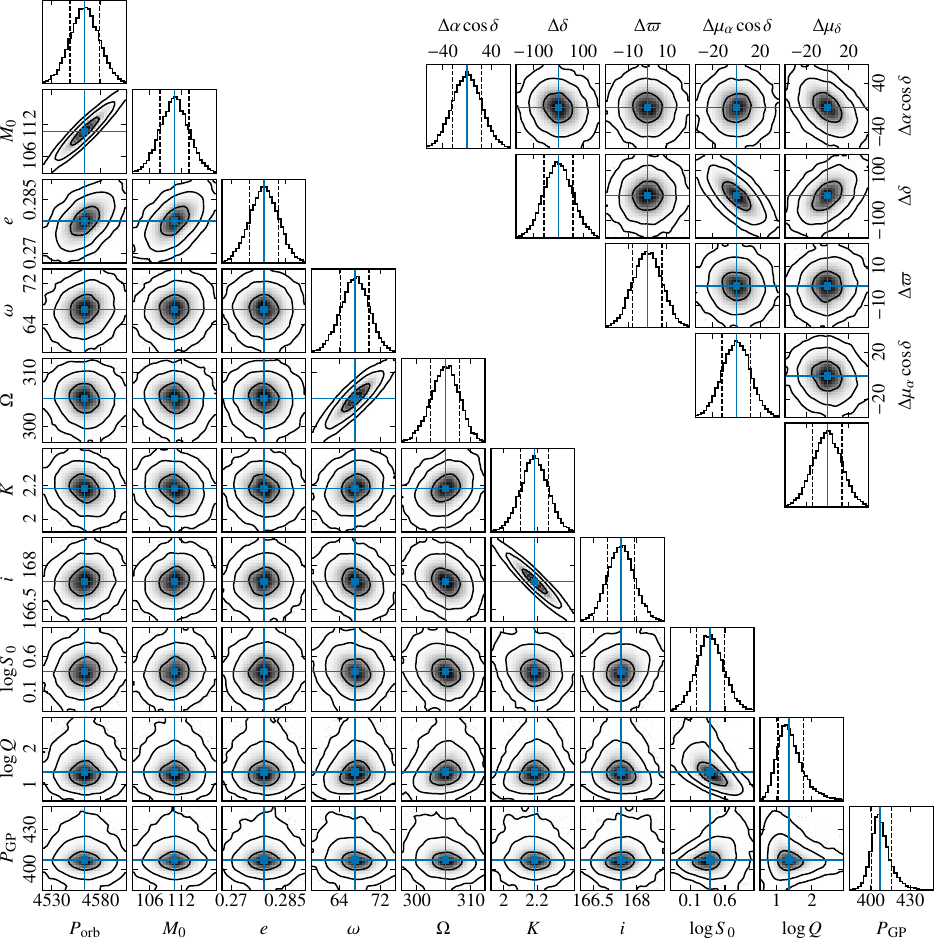}
\caption{Posterior distributions of selected parameters of the adopted model M2 (the velocity offsets and jitters are not shown). Lower left: orbital elements and GP hyperparameters; upper right: astrometric parameters, as offsets from their medians (\autoref{tab:fit}) in $\mu$as and $\mu$as\,yr$^{-1}$. The contours are the 1, 2 and 3$\sigma$ levels of a two-dimensional Gaussian (39.3, 86.5 and 98.9\,per\,cent of the samples), the dashed lines the 15.9th and 84.1st percentiles, and the blue lines the medians. Other units as in \autoref{tab:fit}; logarithms are decimal.}\label{fig:corner}
\end{figure*}

\autoref{tab:logz} lists the Bayesian evidences of the four models, and \autoref{tab:fit} the priors and posteriors of M1--M4. \autoref{fig:nsmodels} compares the main orbital parameters of all models, and \autoref{fig:corner} shows the posteriors of some chosen parameters of M2.

\begin{table}[!h]
\caption{Bayesian evidences of the four models.}
\label{tab:logz}
\centering
\renewcommand{\arraystretch}{1.0}
\setlength{\tabcolsep}{3.2pt}
\begin{tabular*}{\columnwidth}{@{\extracolsep{\fill}}llccr}
\hline\hline
Model & Orbit description & $N_{\rm par}$ & $\ln Z$ & $\Delta\ln Z$ \\
\hline
M1 & Keplerian & 23 & $-2799.5$ & $-86.6$ \\
M2 & Keplerian + SHO GP & 26 & $-2712.9$ & 0 \\
M3 & Keplerian + QP GP & 27 & $-2707.0$ & $+5.8$ \\
M4 & Keplerian + dSHO GP & 28 & $-2713.0$ & $-0.1$ \\

\hline
\end{tabular*}
\tablefoot{QP: quasi-periodic; dSHO: double SHO, mixture of two SHO terms. $N_{\rm par}$: number of free parameters; $\Delta\ln Z$ relative to M2.}
\end{table}

\begin{table*}[p]
\caption{Priors and posteriors of M1 (Keplerian), M2 (Keplerian + SHO GP), M3 (Keplerian + QP GP) and M4 (Keplerian + dSHO GP).}
\label{tab:fit}
\centering
\renewcommand{\arraystretch}{1.22}
\begin{tabular*}{\textwidth}{@{\extracolsep{\fill}}llrrrr}
\hline\hline
Parameter & Prior & M1 & M2 & M3 & M4 \\
\hline
\textit{Orbit of the giant} & & & & & \\
$P$ [d] & $\mathcal{U}(3800, 5200)$ & $4551\pm15$ & $4564\pm15$ & $4570^{+19}_{-18}$ & $4563\pm15$ \\
$K$ [\kms] & $\mathcal{U}(0, 5)$ & $1.989^{+0.089}_{-0.087}$ & $2.184^{+0.083}_{-0.082}$ & $2.008^{+0.214}_{-0.230}$ & $2.186^{+0.082}_{-0.085}$ \\
$e$ & $\mathcal{U}(0, 0.8)$ & $0.2772^{+0.0041}_{-0.0040}$ & $0.2791\pm0.0040$ & $0.2797\pm0.0042$ & $0.2789^{+0.0041}_{-0.0040}$ \\
$\omega$ [deg] & $\mathcal{U}(-150, 210)$ & $61.3\pm3.1$ & $67.0^{+2.7}_{-2.8}$ & $58.9\pm5.9$ & $66.9\pm2.8$ \\
$M_0$ [deg] & $\mathcal{U}(-180, 180)$ & $108.6\pm2.8$ & $110.7^{+2.7}_{-2.8}$ & $111.9\pm3.3$ & $110.6^{+2.8}_{-2.7}$ \\
$i$ [deg] & $\mathcal{U}(0, 180)$ & $168.61^{+0.49}_{-0.50}$ & $167.46\pm0.47$ & $168.5^{+1.3}_{-1.2}$ & $167.45^{+0.48}_{-0.47}$ \\
$\Omega$ [deg] & $\mathcal{U}(90, 450)$ & $300.2^{+2.9}_{-3.0}$ & $305.3^{+2.5}_{-2.7}$ & $296.7\pm5.7$ & $305.1^{+2.6}_{-2.7}$ \\
$M_{\rm giant}$ [\msun] & $\mathcal{N}(1.08, 0.22)$ & $1.08\pm0.22$ & $1.08\pm0.22$ & $1.08\pm0.22$ & $1.08\pm0.22$ \\
\textit{Velocity offsets} [\kms] & & & & & \\
$\gamma_{\rm CfA}$ & $\mathcal{N}(-47.36, 0.30)$ & $-47.27\pm0.11$ & $-47.25\pm0.10$ & $-47.30^{+0.23}_{-0.24}$ & $-47.24\pm0.10$ \\
$\gamma_{\rm NICMASS}$ & $\mathcal{N}(-47.36, 0.30)$ & $-47.49\pm0.16$ & $-47.47^{+0.23}_{-0.22}$ & $-47.38^{+0.27}_{-0.28}$ & $-47.47\pm0.22$ \\
$\gamma_{\rm KPNO}$ & $\mathcal{N}(-47.36, 0.30)$ & $-47.13\pm0.13$ & $-47.17\pm0.16$ & $-47.21^{+0.23}_{-0.24}$ & $-47.16\pm0.16$ \\
$\gamma_{\rm Fairborn}$ & $\mathcal{N}(-47.36, 0.30)$ & $-47.92\pm0.15$ & $-47.78\pm0.13$ & $-47.55\pm0.20$ & $-47.79\pm0.13$ \\
$\gamma_{\rm RVS}$ & $\mathcal{N}(-47.36, 0.30)$ & $-47.78\pm0.10$ & $-47.67\pm0.09$ & $-47.39^{+0.20}_{-0.19}$ & $-47.68\pm0.10$ \\
\textit{Velocity jitters} [\kms] & & & & & \\
$s_{\rm CfA}$ & $\mathcal{U}(0.1, 1)$ & $0.880^{+0.063}_{-0.064}$ & $0.592^{+0.057}_{-0.050}$ & $0.565^{+0.062}_{-0.054}$ & $0.590^{+0.058}_{-0.050}$ \\
$s_{\rm NICMASS}$ & $\mathcal{U}(0.1, 1)$ & $0.392^{+0.184}_{-0.109}$ & $0.440^{+0.218}_{-0.137}$ & $0.404^{+0.254}_{-0.179}$ & $0.440^{+0.228}_{-0.144}$ \\
$s_{\rm KPNO}$ & $\mathcal{U}(0.1, 1)$ & $0.852^{+0.090}_{-0.097}$ & $0.414^{+0.082}_{-0.065}$ & $0.382^{+0.082}_{-0.065}$ & $0.410^{+0.083}_{-0.066}$ \\
$s_{\rm Fairborn}$ & $\mathcal{U}(0.1, 1)$ & $0.763^{+0.091}_{-0.077}$ & $0.491^{+0.066}_{-0.056}$ & $0.407^{+0.067}_{-0.059}$ & $0.484^{+0.066}_{-0.056}$ \\
$s_{\rm RVS}$ & $\mathcal{U}(0.05, 1)$ & $0.671^{+0.062}_{-0.054}$ & $0.276^{+0.035}_{-0.031}$ & $0.100^{+0.056}_{-0.035}$ & $0.273^{+0.036}_{-0.034}$ \\
\textit{Astrometry} & & & & & \\
$\Delta\alpha\cos\delta$ [mas] & $\mathcal{U}(-10, 10)$ & $-1.587\pm0.024$ & $-1.584\pm0.024$ & $-1.584\pm0.025$ & $-1.585\pm0.024$ \\
$\Delta\delta$ [mas] & $\mathcal{U}(-10, 10)$ & $3.411\pm0.058$ & $3.384^{+0.058}_{-0.057}$ & $3.358^{+0.062}_{-0.059}$ & $3.387\pm0.057$ \\
$\Delta\varpi$ [mas] & $\mathcal{U}(-1, 1)$ & $0.3604^{+0.0077}_{-0.0076}$ & $0.3598^{+0.0074}_{-0.0075}$ & $0.3596\pm0.0074$ & $0.3600^{+0.0073}_{-0.0074}$ \\
$\Delta\mu_\alpha\cos\delta$ [\masyr] & $\mathcal{U}(-10, 10)$ & $-3.176\pm0.012$ & $-3.168\pm0.012$ & $-3.175\pm0.015$ & $-3.169\pm0.012$ \\
$\Delta\mu_\delta$ [\masyr] & $\mathcal{U}(-10, 10)$ & $0.552\pm0.014$ & $0.563\pm0.014$ & $0.542^{+0.019}_{-0.018}$ & $0.563\pm0.014$ \\
\textit{GP parameters} & & & & & \\
$S_0$ [km$^2$\,s$^{-2}$\,d] & $\mathcal{U}_\text{log}(10^{-3}, 10^2)$ & -- & $2.43^{+1.45}_{-0.87}$ & -- & -- \\
$Q$ & $\mathcal{U}_\text{log}(2, 1000)$ & -- & $22^{+36}_{-11}$ & -- & -- \\
$P_{\rm GP}$ [d] & $\mathcal{U}(300, 600)$\tablefootmark{a} & -- & $406.9^{+8.4}_{-6.2}$ & $427^{+34}_{-22}$ & $407.2^{+7.7}_{-6.1}$ \\
$\sigma$ [\kms] & $\mathcal{U}_\text{log}(0.05, 1.5)$\tablefootmark{b} & -- & $0.92^{+0.41}_{-0.19}$ & $0.94^{+0.16}_{-0.12}$ & $0.894^{+0.272}_{-0.175}$ \\
$\ell$ [d] & $\mathcal{U}_\text{log}(270, 10\,000)$ & -- & -- & $478^{+405}_{-152}$ & -- \\
$b$ & $\mathcal{U}_\text{log}(10^{-6}, 10^{6})$ & -- & -- & $0.0015^{+0.2174}_{-0.0015}$ & -- \\
$Q_0$ & $\mathcal{U}_\text{log}(1.5, 1000)$ & -- & -- & -- & $12^{+18}_{-9}$ \\
$\delta Q$ & $\mathcal{U}_\text{log}(0.01, 1000)$ & -- & -- & -- & $2.5^{+19.6}_{-2.4}$ \\
$f$ & $\mathcal{U}_\text{log}(10^{-6}, 1)$ & -- & -- & -- & $4^{+223}_{-4}\times10^{-4}$ \\
\textit{Derived parameters} & & & & & \\
$a_1$ [au] & -- & $4.049^{+0.023}_{-0.024}$ & $4.052\pm0.024$ & $4.047^{+0.027}_{-0.026}$ & $4.052\pm0.023$ \\
$\varpi$ [mas] & -- & $1.7493^{+0.0077}_{-0.0075}$ & $1.7488^{+0.0074}_{-0.0075}$ & $1.7485^{+0.0074}_{-0.0075}$ & $1.7490\pm0.0073$ \\
$d$ [pc] & -- & $571.6\pm2.5$ & $571.8^{+2.5}_{-2.4}$ & $571.9^{+2.5}_{-2.4}$ & $571.8\pm2.4$ \\
$\mu_\alpha\cos\delta$ [\masyr] & -- & $-11.233\pm0.012$ & $-11.225\pm0.012$ & $-11.232\pm0.015$ & $-11.226\pm0.012$ \\
$\mu_\delta$ [\masyr] & -- & $-2.129\pm0.014$ & $-2.118\pm0.014$ & $-2.139^{+0.019}_{-0.018}$ & $-2.118\pm0.014$ \\
$M_{\rm NS}$ [\msun] & -- & $1.37^{+0.15}_{-0.10}$ & $1.36^{+0.15}_{-0.11}$ & $1.36^{+0.15}_{-0.10}$ & $1.36^{+0.15}_{-0.10}$ \\
\hline
\end{tabular*}
\tablefoottext{a}{In M2, $P_{\rm GP}=2\pi/\omega_0$ with a log-uniform prior on $\omega_0$.}
\tablefoottext{b}{$\sigma^2=k(0)$ for all kernels; derived as $(S_0\omega_0Q)^{1/2}$ in M2; in M3 the fitted parameter is $\sigma^2$ with $\mathcal{U}(0.0025, 2.25)$\,km$^2$\,s$^{-2}$.}
\tablefoot{Medians and 68.3\,per\,cent intervals; $\mathcal{N}$ is truncated to 0.5--2.5\,\msun\ for $M_{\rm giant}$. $M_0$ refers to BJD\,2445072.3976. Astrometric parameters are corrections to the DR4 single-star solution at J2017.5 ($\alpha=256.6437573^\circ$, $\delta=23.9718184^\circ$, $\varpi=1.389$\,mas, $\mu_\alpha\cos\delta=-8.057$, $\mu_\delta=-2.681$\,\masyr); the derived $\mu$ is the proper motion of the barycentre and $d=1/\varpi$. The offsets $\gamma_k$ are the systemic velocity on the zero point of each data set.}
\end{table*}

\end{appendix}

\end{document}